\documentclass{aa}  
\usepackage{lineno}
\renewcommand{\linenumbers}{}
\usepackage{amsmath}
\usepackage{graphicx}
\usepackage{txfonts}
\usepackage{lipsum}
\usepackage{subcaption}         % necessary for continued figures, example in section 3
\usepackage{lscape}             % to rotate a single page table, example in appendix.
\usepackage{placeins}           % useful with \FloatBarrier, to keep 
\usepackage{booktabs}                                
\usepackage{hyperref}
\usepackage{threeparttable}
\usepackage{orcidlink}

\begin{document}

   \title{What is the physical origin of the 4 mHz power enhancement in the coronal Alfv\'{e}n wave power spectrum?}

   \subtitle{}
   \titlerunning{4 mHz power enhancement of coronal Alfv\'{e}n waves}

   \author{Chengzhi Li\inst{1} \orcidlink{0009-0006-1936-7146}
        \and Li Xue\inst{1} \orcidlink{0000-0002-0279-417X}
        }
   \authorrunning{Li and Xue}
   \institute{Department of Astronomy, Xiamen University, 361005, Fujian, China\\
   \email{lixue@xmu.edu.cn}}

   \date{Received September 30, 20XX}

% \abstract{}{}{}{}{}
% 5 {} token are mandatory
 
  \abstract
   {Observations of coronal Alfv\'{e}n waves have demonstrated the ubiquitous presence of 4 mHz power enhancements, persistently observed throughout the solar cycle. These enhancements are suspected to result from a double mode conversion of photospheric acoustic waves propagating upward through magneto-acoustic portals.}
   {A recent simulation study has demonstrated the double mode conversion and filtering of photospheric acoustic waves by sunspot magnetic fields, enhancing the $\sim$4 mHz Alfv\'{e}n wave signal. However, sunspots occupy only a small fraction of the solar surface, which cannot fully account for the ubiquitous presence of the 4 mHz coronal signal. Therefore, it is necessary to employ a similar methodology to investigate the corresponding process in the solar quiet regions, which constitutes the primary objective of this study.} 
   {We employ the MANCHA3D code to perform three-dimensional simulations of wave propagation within a synthetic quiet-Sun magnetic field configuration, characterized by weaker magnetic fields than those in sunspot regions. Our simulations use both a broadband driver that mimics photospheric $p$-mode perturbations and a monochromatic 4 mHz driver just above the solar transition region.}
   {Six simulations with distinct configurations are carried out. Wave propagation is investigated using the instantaneous velocity projections at 3240 s and their corresponding time evolution sequences. The power spectra of individual wave modes in the corona are measured and discussed at $4.52$ Mm altitude.}
   {Photospheric perturbation filtering alone appears unlikely to fully account for the observed 4 mHz enhancement of coronal Alfv\'{e}n waves. Our scenario, in which the 4 mHz perturbations originate just within the solar transition region, offers a plausible explanation for the ubiquity of this signal when the relative amplitude is large enough. Because the driver amplitudes and their assumed symmetric geometry are not constrained by observations, the present simulations demonstrate the viability of this scenario rather than establish its origin.}


   \maketitle

%%%%%%%%%%%%%%%%%%%%%%%%%%%%%%%%%%%%%%%%%%%%%%%%%%%%%%%%%%%%%%
\section{Introduction}\label{sec:intro}
Magnetohydrodynamic (MHD) waves, particularly Alfv\'{e}nic waves, are considered pivotal in facilitating energy transfer through the solar atmosphere \citep{Osterbrock1961, Jess2015, Nakariakov2020, VanDoorsselaere2020}. This special interest in Alfv\'{e}nic waves stems from their incompressibility, which makes it difficult to dissipate their energy, thereby facilitating efficient long-distance propagation \citep{Cranmer2005, Morton2023}. Global observations of coronal Doppler velocities of \cite{Morton2019} have revealed that the solar internal acoustic modes (or $p$-modes) also contribute to the basal flux of Alfvén waves, supporting the hypothesis that the associated Poynting flux is primarily generated by the continuous buffeting of magnetic fields by turbulent convective cells \citep{Suzuki2005, Cranmer2005, VanBallegooijen2011}. 

Notably, \cite{Morton2019} found that coronal Alfv\'{e}nic waves exhibit an enhanced power spectrum at $\sim$4 mHz, which exceeds the $\sim$3 mHz expected from photospheric convective driving \citep[e.g.][]{Hansen2012, Miriyala2025}. To address this discrepancy, \cite{Miriyala2025} demonstrated through MHD wave simulations how the $\sim$3 mHz enhanced power spectrum from the photosphere is filtered into a $\sim$4 mHz one by magnetic fields. In observations of \cite{Morton2019}, this $\sim$4 mHz enhancement also exhibits a notable characteristic of being both spatially ubiquitous and temporally persistent throughout the solar cycle. However, simulations of \cite{Miriyala2025} relied on a sunspot magnetic structure, which occupies only a small fraction of the solar surface. Therefore, analogous simulations for the solar quiet region, which covers over $90\%$ of the solar surface and has a less intense magnetic field compared to sunspots \citep{Sanchez2011}, are essential to elucidate the cross-cycle ubiquity of the $\sim$4 mHz enhancement. This constitutes the primary objective of this study.

On the other hand, we hold a distinct perspective regarding the origin of 4 mHz power enhancement of coronal Alfv\'{e}nic waves \citep{Xue2025}. In that study, we constructed a spherically symmetric hydrodynamic model of the solar atmosphere (hereafter Model-2025). It includes partial ionization effects and radiative cooling from spectral line emission (at solar abundances) and bremsstrahlung radiation, and it describes the gravitationally stratified atmosphere from the solar surface to a height of $0.25\,R_{\odot}$. At the lower boundary all three basic hydrodynamic quantities are fixed, with the density and temperature set to their observed mean values at the solar surface and the radial velocity set to zero, so the boundary is fully static. The chromosphere, transition region, and lower corona are not prescribed as a temperature--density profile but emerge from the hydrodynamic equations under artificial heating over the 0--2000 km range above the solar surface. The heating model has a single free parameter, which we tune so that the artificial heat flux lies within the range spanned by several observations of the quiet-Sun chromospheric energy flux. The emergent chromosphere evolves continually, and its mean profile is qualitatively similar to the quiet-Sun VAL-C model \citep{Vernazza1981}. Overall, Model-2025 is a toy model that incorporates two realistic ingredients (partial ionization and radiative cooling) while remaining far from the real solar atmosphere. It nevertheless develops $p$-mode oscillations whose power peaks at about 4 mHz ($3.9$--$4.07$ mHz, compared with $4.0\pm0.1$ mHz in \cite{Morton2019}). This frequency is not the acoustic cutoff frequency but the resonance of a cavity just above the transition region, where the height-dependent acoustic cutoff allows $\sim4$ mHz waves to propagate freely. Their upward energy flux, about $2.8\times10^5$ erg cm$^{-2}$ s$^{-1}$, is comparable to the 4 mHz Alfv\'{e}nic wave flux of $\sim1.5\times10^5$ erg cm$^{-2}$ s$^{-1}$ estimated from the observations of \cite{Morton2019}.

Model-2025 is purely hydrodynamic and cannot generate Alfv\'{e}nic waves directly. We 	therefore postulate that such $p$-mode oscillations, if they exist in reality, transfer 	their energy to Alfv\'{e}nic waves via double mode conversion 	\citep{Cally2008,Cally2011,Cally2017} shortly after they are generated in the transition 	region. Because the oscillations are excited above the chromosphere, this scenario avoids 	the difficulty that acoustic waves face in penetrating the acoustic-damping chromosphere, 	and could thus account for the ubiquity of the 4 mHz power enhancement of coronal 	Alfv\'{e}nic waves reported by \cite{Morton2019}. A further objective of this paper is to 	examine whether a prescribed 4 mHz $p$-mode perturbation driver can excite coronal 	Alfv\'{e}n waves similar to those observed. Such an examination would provide an indirect 	test of the scenario proposed in \cite{Xue2025}.

To avoid introducing additional uncertainties by constructing a new model, we opted to employ established, mature methods for our proposed MHD wave propagation simulations in this paper. After a systematic review of the literature, we identified not only the work of \cite{Miriyala2025} but also the MHD simulations of wave propagation in the solar quiet region by \cite{Santamaria2015} as key references. The study of \cite{Santamaria2015} focused solely on isolated characteristic frequencies ($\sim$3 mHz, $\sim$5 mHz) and the relevant acoustic-magnetic double mode conversion, which is insufficient to explain the $\sim$4 mHz enhancement identified by \cite{Morton2019}. To achieve our research goal, we replace the sunspot magnetic structure of \cite{Miriyala2025} with the quiet region one from \cite{Santamaria2015} and replicated their methodology.

This paper is arranged as follows. The model is presented in Section \ref{sec_model}. The numerical settings, such as the computational grid, initial conditions and boundary conditions, are presented in Section \ref{sec_settings}. The numerical results are presented and discussed in Section \ref{sec_results}. We summarize and conclude in Section \ref{sec_conclusion}.

\section{Model}\label{sec_model}
\subsection{Basic equations}
Following \cite{Miriyala2025} and \cite{Santamaria2015}, we perform simulations of MHD wave propagation by solving the nonlinear perturbation equations, with the equilibrium state excluded from the formulation. We employ the MANCHA3D code \citep{Modestov2024} to carry out fully 3D simulations, which represent a natural extension of the 2.5D and 2D ones adopted in \cite{Miriyala2025} and \cite{Santamaria2015} respectively. The system of MHD equations under consideration is expressed in conservative form,
\begin{gather}
\frac{\partial \rho}{\partial t} + \nabla \cdot (\rho \boldsymbol{v}) = 0,
\label{eqn_mhd_1} 
\\ \frac{\partial (\rho \boldsymbol{v})}{\partial t} + \nabla \cdot \left[
\rho \boldsymbol{v}\boldsymbol{v} + \left( p + \frac{\boldsymbol{B}^2}{2\mu_0} \right) \boldsymbol{I} - \frac{\boldsymbol{B}\boldsymbol{B}}{\mu_0}
\right] = \rho \boldsymbol{g},
\label{eqn_mhd_2}
\\ \frac{\partial e}{\partial t} + \nabla \cdot \left[\boldsymbol{v}\left(e+p+\frac{\boldsymbol{B}^2}{2\mu_0}\right)-\frac{\boldsymbol{B}(\boldsymbol{v}\cdot\boldsymbol{B})}{\mu_0}\right] = \rho \boldsymbol{g}\cdot \boldsymbol{v} \label{eqn_mhd_4}
\\ \frac{\partial \boldsymbol{B}}{\partial t} = \nabla \times (\boldsymbol{v} \times \boldsymbol{B}),
\label{eqn_mhd_3}
\end{gather}
where $\rho$, $\boldsymbol{v}$, $e$, $p$, $\boldsymbol{B}$, $\boldsymbol{g}$, $\mu_0$ and $\boldsymbol{I}$ are the density, velocity, total energy, pressure, magnetic field, gravitational acceleration, magnetic permeability, and identity tensor, respectively. We employ an ideal gas equation of state with $\gamma=5/3$, and the total energy, including the kinetic, internal and magnetic energy, is given by 
\begin{gather}
  e=\frac{1}{2}\rho v^2+\frac{p}{\gamma-1}+\frac{B^2}{2\mu_0}.
\end{gather} 
We also activate the non-ideal MHD physics modules in MANCHA3D for the practical simulations, while the actual effects of these non-ideal mechanisms are significantly suppressed. This configuration retains the numerical stabilization benefits brought by these physical terms, without severely distorting the propagation behavior of MHD waves.

\subsection{Computational domain and magnetic field configuration}\label{sec:model_magnetic}
We define the computational domain in Cartesian coordinates ($x,y,z$) as a cuboid with dimensions $15\,\rm{Mm}\times 15\,\rm{Mm}\times 12\,\rm{Mm}$, covering the ranges $x,y\in [0,15]$ Mm and $z\in [-2,10]$ Mm (see Figure \ref{fig:1+}a). Following \cite{Miriyala2025} and \cite{Santamaria2015}, we define $x$ and $y$ as coordinates in the horizontal plane, and $z$ as the altitude coordinate with the photosphere set as the zero-altitude reference. Accordingly, $z<0$ corresponds to the region below the photosphere, while $z>0$ represents the region above it.

\begin{figure}
    \centering
    \includegraphics[width=\linewidth]{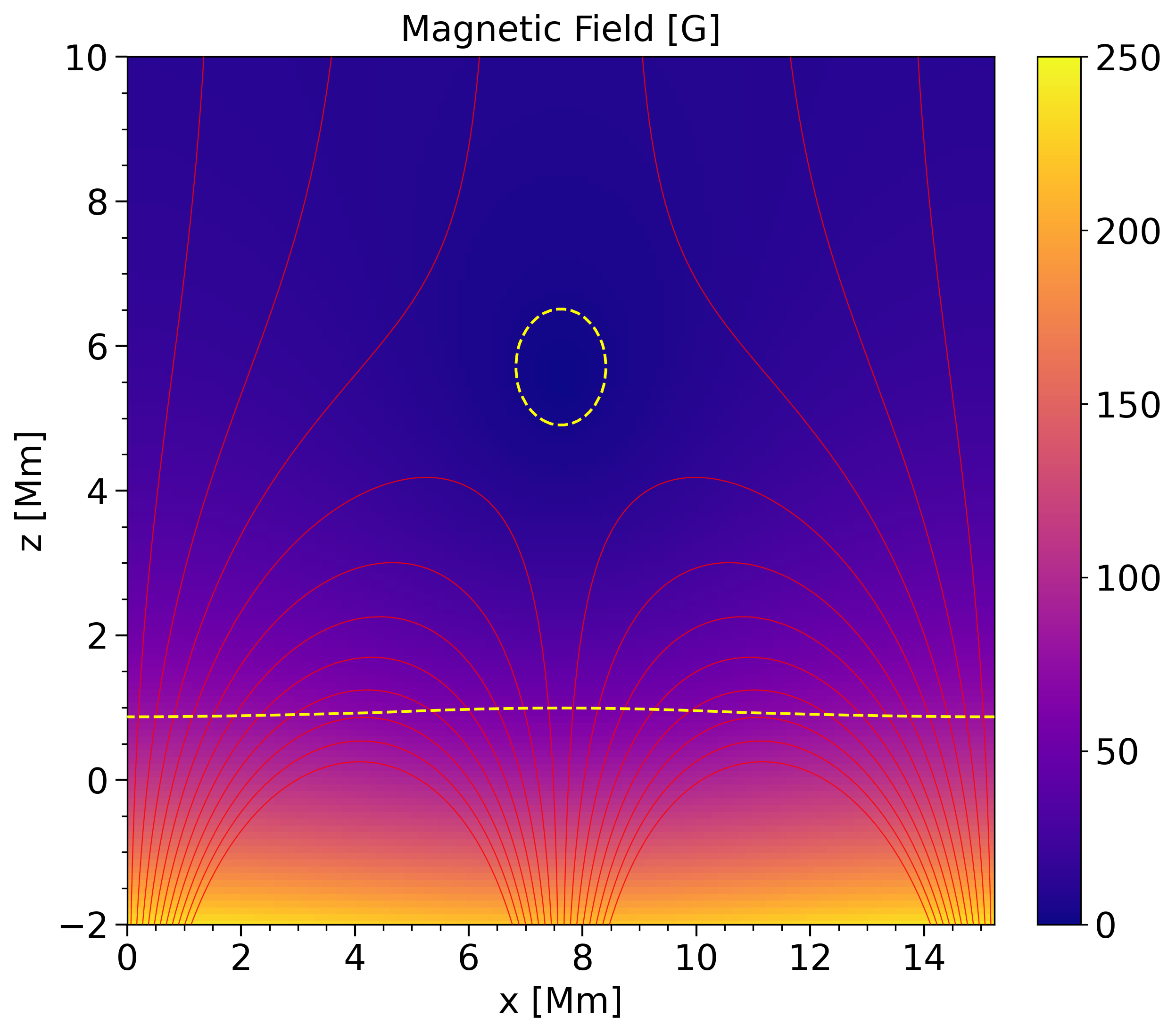}
    \caption{The magnetic field strength distribution from below the photosphere ($-2\ \mathrm{Mm}$) to the corona ($10\ \mathrm{Mm}$) at $y=7.5$ Mm. The red solid lines are magnetic field lines, and the yellow dashed circle and horizontal line both represent the contour of $\beta=1$.}
    \label{fig:1}
\end{figure}

\begin{figure*}[htbp]
	\centering
	\begin{subfigure}[b]{0.334\textwidth}
		\centering
		\includegraphics[width=\linewidth]{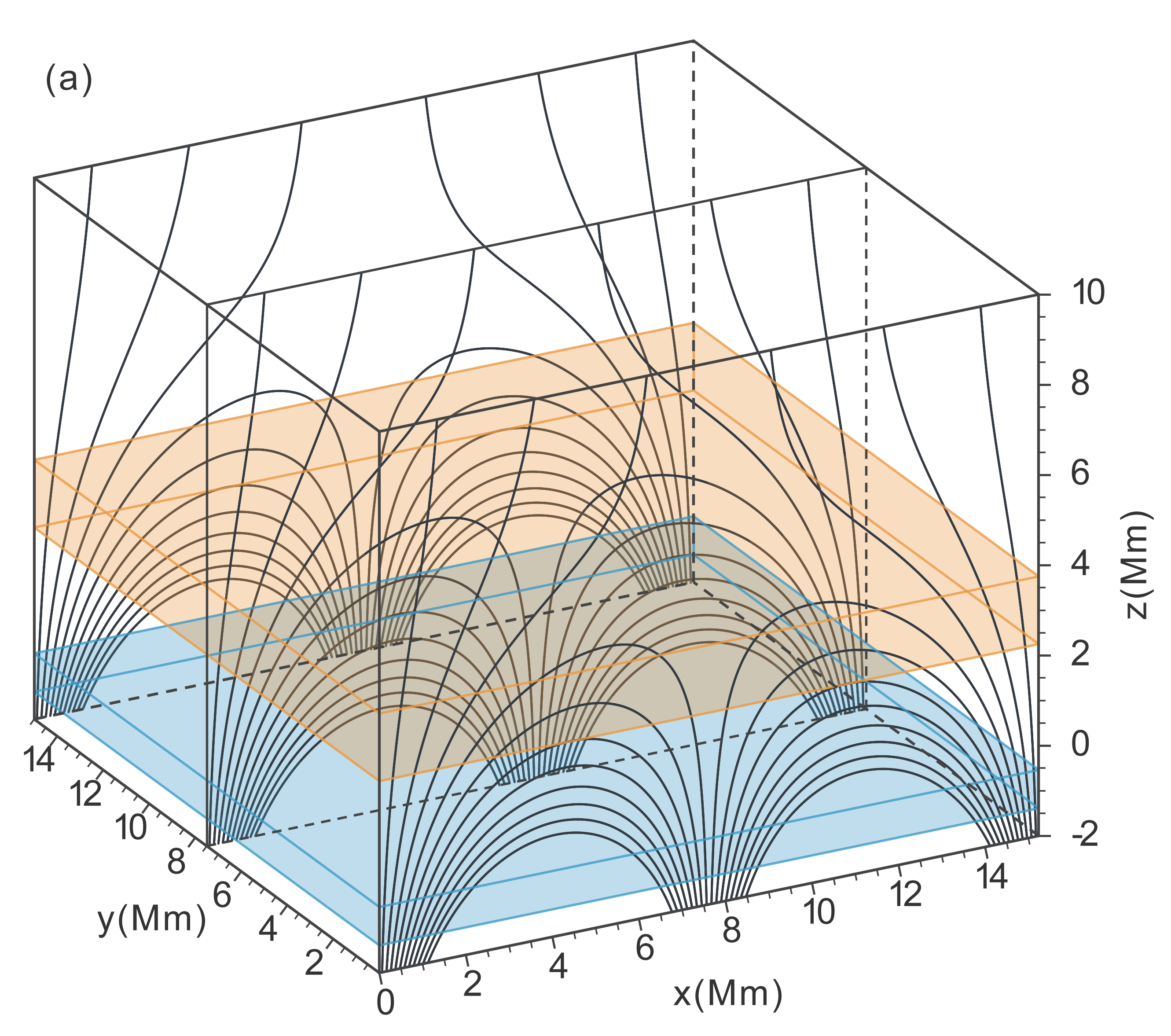}
	\end{subfigure}\hfill
	\begin{subfigure}[b]{0.333\textwidth}
		\centering
		\includegraphics[width=\linewidth]{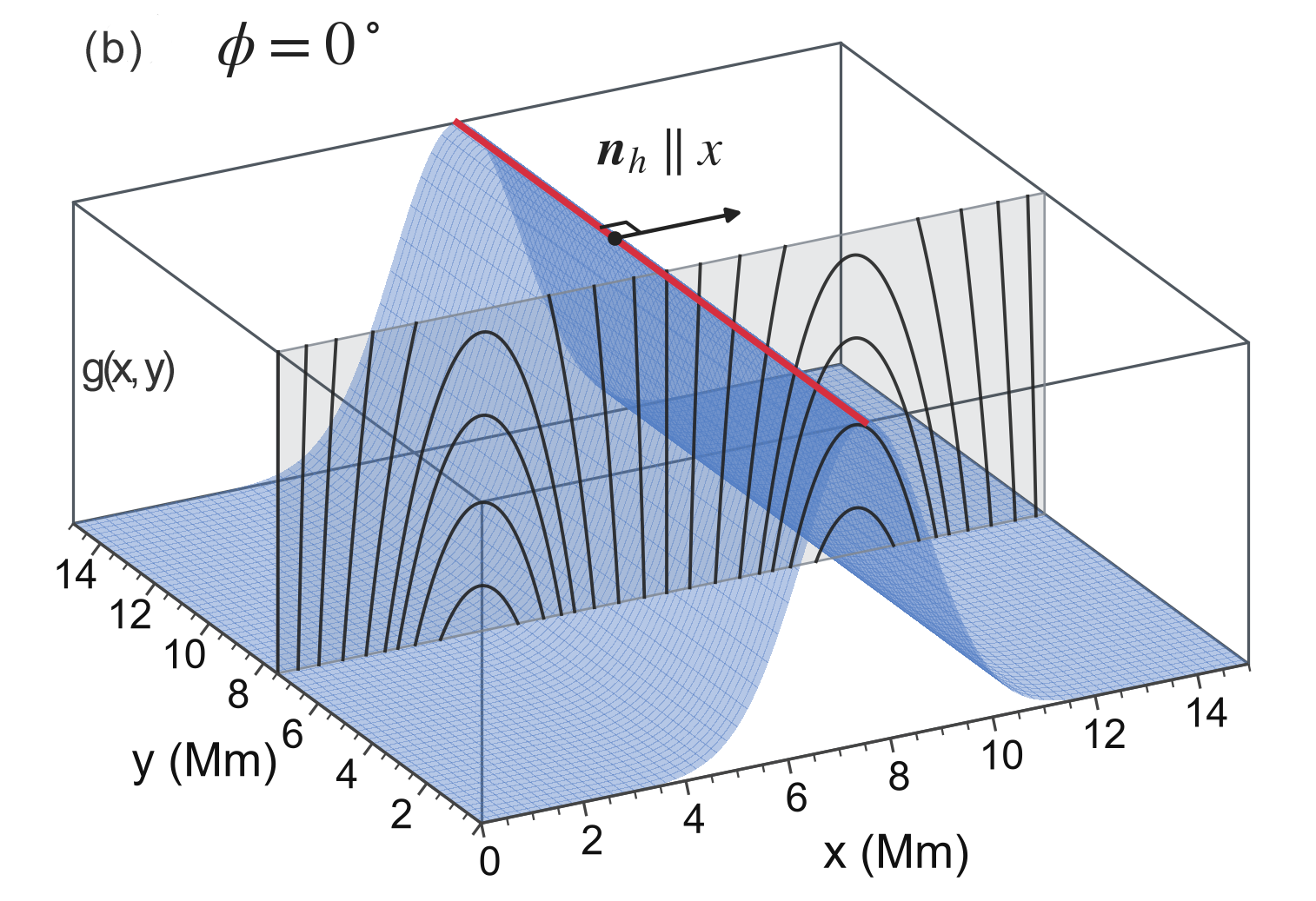}
	\end{subfigure}\hfill
	\begin{subfigure}[b]{0.333\textwidth}
		\centering
		\includegraphics[width=\linewidth]{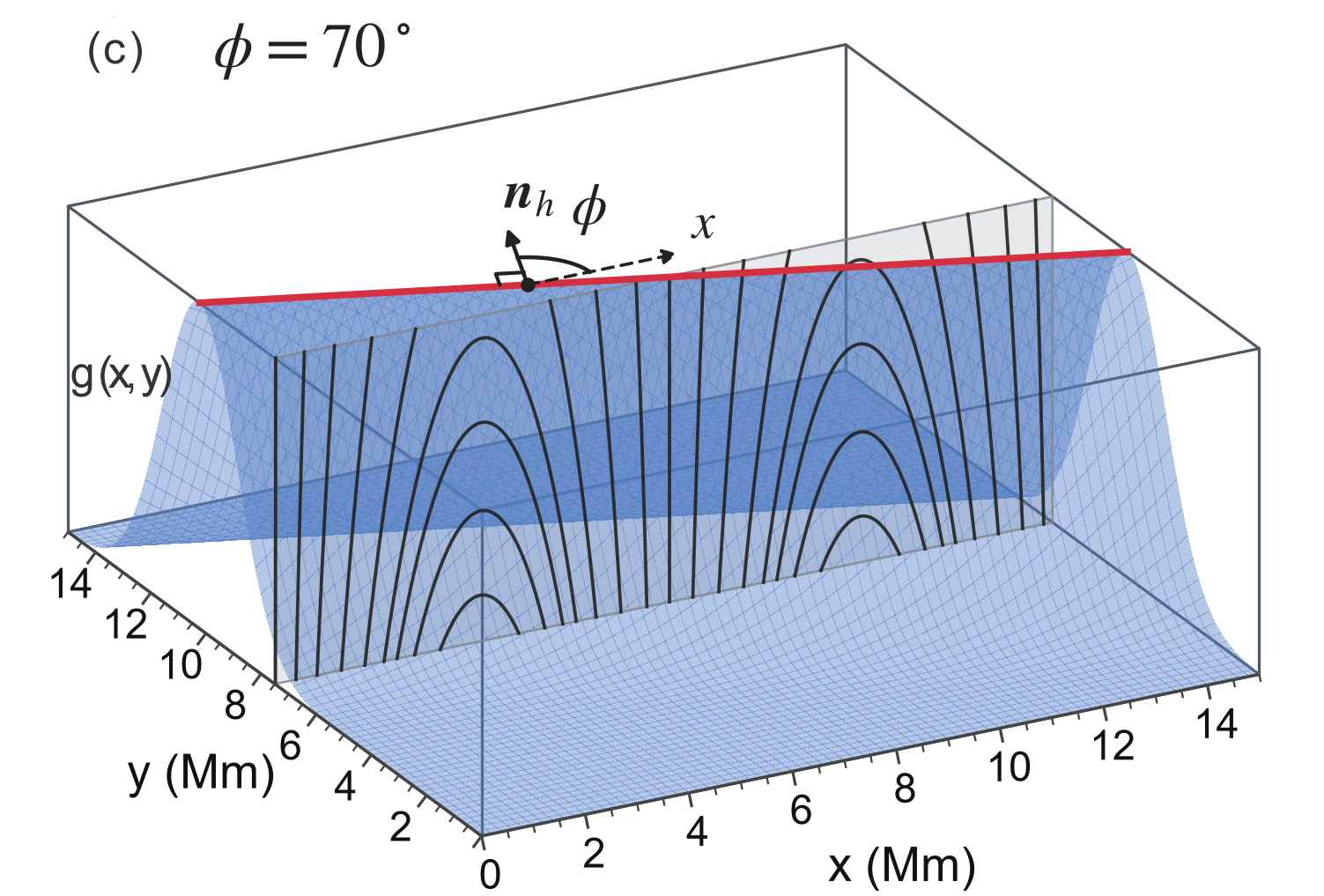}
	\end{subfigure}
	\caption{3D sketches of the magnetic topology and of the pulse profile. Panel (a) shows the magnetic field topology and the vertical deployment intervals of the broadband ($-1.39$ to $-0.54$ Mm, blue plane) and 4 mHz ($2.25$ to $3.75$ Mm, orange plane) perturbation drivers. Panels (b) and (c) show the pulse profile adopted in these drivers for $\phi=0^{\circ}$ and $\phi=70^{\circ}$, respectively. In panels (b) and (c), the blue surface is the Gaussian ridge function $g(x,y)$ defined by Equation~(\ref{eq:gxy}), with the red line marking its extent. The solid and dashed arrows give the horizontal normal to the ridge and the $x$-direction, and the angle between them defines $\phi$.}
	\label{fig:1+}
\end{figure*}

We construct the 3D magnetic field required for our simulations by translating and replicating the 2D quiet-Sun magnetic structure used in \cite{Santamaria2015} along the $y$-axis. This processing rigorously satisfies the divergence-free constraint of the magnetic field, preserving all the inherent properties of the original 2D magnetic structure. The three components of this magnetic field can be written as,
\begin{gather}
B_{0x} = B_{00}\exp\left(-kz\right)  \sin(kx),
\label{eqn_mhd_4} 
\\ B_{0y} = 0,
\label{eqn_mhd_5}
\\ B_{0z} = B_{u}+B_{00}\exp\left(-kz\right)  \cos(kx), 
\label{eqn_mhd_6}
\end{gather}
where $k$ is the spatial scale, and $B_{00}$ and $B_{u}$ are the magnetic field strengths in the photosphere and corona, respectively. Following \cite{Santamaria2015}, we adopt $B_{00} = 100$ G and $B_{u} = 10$ G for our study of the quiet-Sun region, which are significantly weaker than the $2200$ G subphotospheric magnetic field of sunspots used in \cite{Miriyala2025}. The 2D slice of this magnetic field configuration is shown in Figure \ref{fig:1}, while the corresponding 3D sketch of the magnetic topology is presented in Figure \ref{fig:1+}a.

A null point (locating at the center of the yellow dashed circle in Figure \ref{fig:1}) exists in this field configuration. It is a location where the magnetic field strength is zero and the plasma $\beta$($=P_{\rm{gas}}/P_{\rm{mag}}$) becomes infinite. At this point, the  Alfv\'{e}n speed vanishes, implying that Alfv\'{e}n waves are trapped while only acoustic waves can propagate through, thus the behavior of magnetic waves are drastically affected in the vicinity of this null point.

\subsection{Hydrostatic equilibrium model}\label{sec:model_Hydrostatic}
\begin{figure}
    \centering
    \includegraphics[width=1\linewidth]{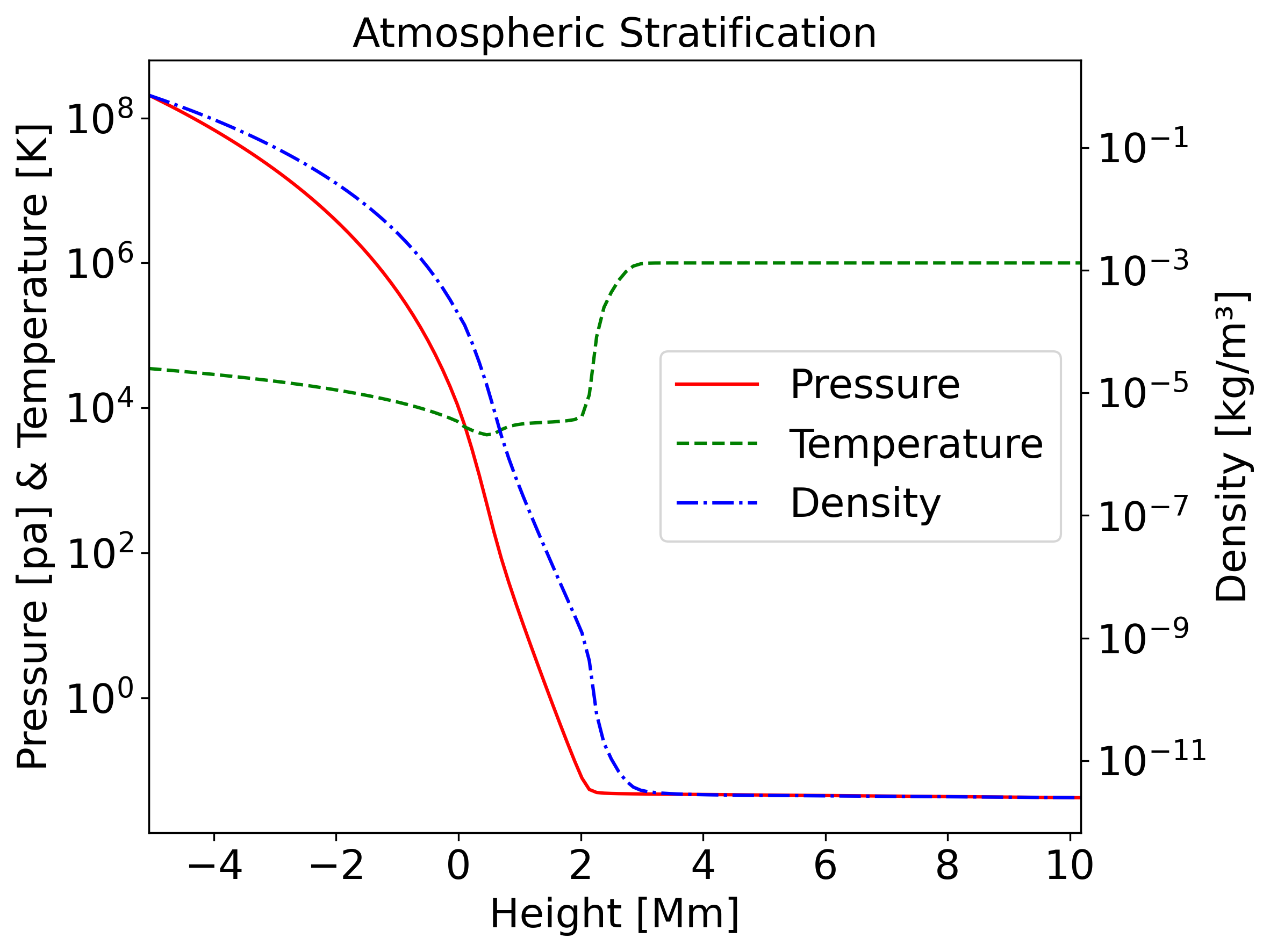}
    \caption{The distribution of pressure (red solid line), temperature (green dashed line), and density (blue dash-dotted line).}
    \label{fig:2}
\end{figure}

Our approach to constructing the hydrostatic equilibrium model is similar to that of \cite{Santamaria2015}, i.e., starting from defining the temperature structure as a function of altitude $z$. The key difference between our model and \cite{Santamaria2015} lies in the subphotospheric region ($z<0$). While \cite{Santamaria2015} adopted a convectively stabilized modification of \cite{Christensen-Dalsgaard1996} \citep[see][]{Parchevsky2007a}, our subphotospheric structure directly uses the original Model S of \cite{Christensen-Dalsgaard1996}, which is intrinsically convectively unstable. This choice better facilitates the capture of realistic wave propagation, especially for broadband waves, whereas \cite{Santamaria2015} only focused on monochromatic waves in a stabilized stratification. For the super-photospheric structure, we follow \cite{Santamaria2015} by adopting the VAL-C model from \cite{Vernazza1981}, which covers both the chromosphere and the transition region spanning $0$ Mm to $2.3$ Mm (hereafter all length quantities refer to the altitude $z$ unless otherwise specified). We maintain a constant temperature of $1$ MK in the lower corona across the range of $4$ Mm to $10$ Mm, and apply cubic spline interpolation between $2.3$ Mm and $4$ Mm to smoothly bridge the two temperature profiles. With this temperature profile, the pressure and density in the same altitude range can be calculated under the hydrostatic equilibrium as following \citep{Santamaria2015},
\begin{gather}
H_p = \frac{R_{\rm{gas}} T_0}{g\mu}, 
\label{eqn_mhd_7} 
\\ \frac{\mathrm{d} p_0}{\mathrm{d} z} + \frac{p_0}{H_p} = 0,
\label{eqn_mhd_8}
\\ \rho_0 = \frac{p_0}{gH_p},
\label{eqn_mhd_9}
\end{gather}
where, $T_0$, $p_0$ and $\rho_0$ are the temperature, the pressure and the density in the equilibrium (shown in Figure \ref{fig:2}), and $H_p$, $g$, $R_{\rm{gas}}$ and $\mu$ are the pressure scale height, the gravitational acceleration, the gas constant and the mean atomic weight, respectively. Figure \ref{fig:2} shows a temperature profile with a rapid increase around $z=2.2$ Mm. This temperature rise causes a decrease in the mean atomic weight $\mu$ due to gas ionization. Accordingly, we follow \cite{Miriyala2025} to set $\mu=1$ (neutral hydrogen) below $2.2$ Mm and extrapolate downward to $\mu=0.5$ (fully ionized hydrogen) above $2.2$ Mm using the extrapolation function,
\begin{gather}
\mu = 0.5 + 0.5 \cdot e^{\kappa(z_i - z)}, 
\label{eqn_mhd_10}
\end{gather}
where $z_i$($=2.2$ Mm) is the initial height for the extrapolation, and $\kappa$ is the steepness parameter governing the rate of transition.

\section{Numerical settings}\label{sec_settings}
\subsection{Boundary conditions}\label{sec:Numerical_Boundary}
In our simulations, periodic boundary conditions are applied in the horizontal directions ($x$- and $y$- directions) and a outflow condition is imposed at the bottom boundary located at $-2$ Mm. The entire simulation domain is large enough that waves exiting from the horizontal boundaries cannot enter back to make spurious physical effects. Meanwhile, the spurious reflections from the top boundary are reduced by a hybrid diffusive-absorbing boundary condition, which consists of a diffusion layer from 6 Mm to 10 Mm and a perfectly matched layer from 8 Mm to 10 Mm (including 21 grid points) acting as the wave absorber. These boundary conditions are all readily implemented by calling the standard boundary condition module in MANCHA3D \citep{Modestov2024}, and have been widely applied in numerous previous studies of MHD wave propagation  \citep{Khomenko2008,Felipe2010,Khomenko2012,MacBride2022}.

\subsection{Broadband and monochromatic drivers}\label{sec:Numerical_Broadband}
To serve our discussion in this study, we deploy two specific types of $p$-mode drivers, broadband and monochromatic, in our simulations to generate waves. 

Firstly, we fully reproduce the broadband driver adopted in \cite{Miriyala2025} within the subphotosphere between $-1.39$ Mm and $-0.54$ Mm (blue plane in Figure \ref{fig:1+}a), aiming to mimic the observed $p$-mode spectrum \citep{Rhodes1997}. This driver consists of $200$ sinusoidal perturbations, whose periods are uniformly distributed between $100$ s and $600$ s (frequency range from $1.67\ \rm{mHz}$ to $10\ \rm{mHz}$). The velocity amplitude of each perturbation mode $V_n$ can be described by a Gaussian function in the frequency space,
\begin{gather}
V_n = v_0 \exp\left( -\frac{1}{2} \left( \frac{\nu_n - \nu_c}{\sigma_\nu} \right)^2 \right),
\label{eq:gaussian_broadband_driver}
\end{gather}
where $v_0=2\times 10^{-4}\,\mathrm{m} \cdot \mathrm{s}^{-1}$ (see the 3rd column of Table \ref{tab:simulation_3col}) is the peak velocity amplitude, following the setting used by \cite{Miriyala2025} (they keep the initial perturbations small to ensure the waves remain linear through mode conversion and amplification with height, treating the amplitude as a free normalization of the spectral shape rather than reproducing observed amplitudes), $\nu_n$ is the frequency of the $n$-th mode, $\nu_c = 3.125\ \rm{mHz}$ is the central frequency that is consistent with the peak frequency of observed $p$-mode spectrum, and $\sigma_\nu = 0.5$ mHz is the standard deviation that determines the bandwidth. The pulse profile can be described as an oriented Gaussian ridge in the 2D plane, defined as
\begin{gather}
  g(x,y) = \exp\left(-\frac{1}{2}\left(\frac{\left(x-x_0\right)\cos\phi+\left(y-y_0\right)\sin\phi}{\sigma_h}\right)^2\right), \label{eq:gxy}
\end{gather}
where the central axis of this ridge passes through the point $(x_0,y_0)=(7.5\rm{Mm},7.5\rm{Mm})$ and the horizontal normal of this ridge is oriented at an angle $\phi$ relative to the $x$-axis (see Figure \ref{fig:1+}bc for the 3D sketch of this pulse profile). In the direction perpendicular to this central axis, $g(x,y)$ follows a 1D Gaussian profile, with its width of $\sigma_h=1.25\rm{Mm}$. 

The perturbation forms of this broadband driver can be determined using the analytical solution of acoustic-gravity waves \citep{Mihalas1984,Khomenko2012} as

\begin{align}
\delta V_z &= \sum_{n=1}^{200} V_n \, g(x,y) \notag\\
&\quad \times \exp\left( \frac{z}{2H} + k_{zi} z \right) \sin\left( \omega_n t - k_{zr} z + \Phi_n \right), \label{eq:delta_Vz} \\[6pt]
\frac{\delta p}{p_0} &= \sum_{n=1}^{200} V_n |P_n| \, g(x,y) \notag\\
&\quad \times \exp\left( \frac{z}{2H} + k_{zi} z \right) \sin\left( \omega_n t - k_{zr} z + \phi_{P_n} + \Phi_n \right),  \label{eq:delta_p} \\[6pt]
\frac{\delta \rho}{\rho_0} &= \sum_{n=1}^{200} V_n |R_n| \, g(x,y) \notag\\
&\quad \times \exp\left( \frac{z}{2H} + k_{zi} z \right) \sin\left( \omega_n t - k_{zr} z + \phi_{R_n} + \Phi_n \right), \label{eq:delta_rho}
\end{align}
where $H$, $\omega_n$ ($=2\pi\nu_n$), $\Phi_n$, $k_{zr}$ and $k_{zi}$ are the density scale height, the angular frequency, the random phase, the real and imaginary vertical wavenumbers, respectively. Since it is a $p$-mode driver, equations (\ref{eq:delta_Vz}), (\ref{eq:delta_p}), and (\ref{eq:delta_rho}) only define the perturbations in vertical velocity, pressure, and density associated with the acoustic mode. Subsequently, the magnetic field in our simulations are consistently perturbed under these perturbations, thus enabling us to examine the effectiveness of magnetic mode generation within the quiet-Sun environment.

Given the angular frequency $\omega_n$, the vertical wavenumber can be derived from the dispersion relation of acoustic-gravity waves in an isothermal atmosphere, 
\begin{equation}
k_z = k_{zr} + i k_{zi} = \frac{\sqrt{\omega_n^2 - \omega_{\rm{ac}}^2}}{c_{\rm{s}}},
\label{eq:vertical_wavenumber}
\end{equation}
where, $\omega_{\rm{ac}} = \gamma g / 2c_{\rm{s}}$ is the isothermal acoustic cut-off angular frequency. The amplitudes and relative phase shifts of each perturbation are given as
\begin{align}
|P_n| &= \frac{\gamma}{\omega_n} \sqrt{k_{zr}^2 + \left( k_{zi} + \frac{1}{2H} \frac{(\gamma - 2)}{\gamma} \right)^2}, \label{eq:Pn}\\[6pt]
|R_n| &= \frac{1}{\omega_n} \sqrt{k_{zr}^2 + \left( k_{zi} - \frac{1}{2H} \right)^2}, \\[6pt]
|\phi_{P_n}| &= \arctan\left( \frac{k_{zi}}{k_{zr}} + \frac{1}{2H k_{zr}} \frac{(\gamma - 2)}{\gamma} \right), \\[6pt]
|\phi_{R_n}| &= \arctan\left( \frac{k_{zi}}{k_{zr}} - \frac{1}{2H k_{zr}} \right). \label{eq:phiRn}
\end{align}

It is noted that the Gaussian spectral envelope of this broadband driver (Eq. \ref{eq:gaussian_broadband_driver}) exhibits rapid roll-off on both sides of the central frequency, virtually producing the high-frequency tail truncation. \cite{Miriyala2025} implicitly acknowledged this issue in their work by explicitly stating that they do not attempt to simulate the high-frequency regime. However, as directly seen in their Figure 4, their Gaussian envelope fully encloses the observed mean $p$-mode spectrum across $\sim1.5$ – $4.5$ mHz via its tuned standard deviation, falling below the observed spectrum above $\sim4.5$ mHz outside their primary focus and forming a substantial truncation. In order to reduce comparison complexity with their results, we replicate their driver setup, keeping input amplitudes greater than or equal to the observed $p$-mode spectrum and avoiding the $\sim4$ mHz underpowered bias from Gaussian truncation. We also note that the Ricker wavelet function, adopted in some prior studies \citep[e.g. ][]{Parchevsky2007a,Parchevsky2007b}, exhibits a more gradual high-frequency power decay than the Gaussian function, and produces a spectral envelope that properly reproduces the characteristic solar-like high-frequency tail. This more physically realistic envelope, however, lies outside the current study scope, and we reserve its full implementation for a dedicated follow-up work.

Secondly, we adopt a $4$ mHz monochromatic driver, motivated by our previous simulation work \citep{Xue2025} that identified a 4 mHz $p$-mode excited in the transition region and amplified in a resonant cavity at the base of the corona. The perturbation forms of this monochromatic driver are similar to those of the above broadband driver (Equations (\ref{eq:delta_Vz})-(\ref{eq:delta_rho})), and can be written as

\begin{align}
\delta V_z & = v_{\rm{m}}\, g(x,y) \exp\left( -\frac{1}{2}\left(\frac{z-z_{\rm{m}}}{\sigma_z}\right)^2 \right) \notag\\
&\quad \times \exp\left( \frac{z}{2H} + k_{zi} z \right) \sin\left( \omega_{\rm{m}} t - k_{zr} \left(z-z_{\rm{m}}\right) \right), \label{eq:dVz} \\[6pt]
\frac{\delta p}{p_0} & = v_{\rm{m}}\left|P_{\rm{m}}\right|\, g(x,y) \exp\left( -\frac{1}{2}\left(\frac{z-z_{\rm{m}}}{\sigma_z}\right)^2 \right) \notag\\
&\quad \times \exp\left( \frac{z}{2H} + k_{zi} z \right) \sin\left( \omega_{\rm{m}} t - k_{zr} \left(z-z_{\rm{m}}\right) +\phi_{P_{\rm{m}}}\right),  \label{eq:dp} \\[6pt] 
\frac{\delta \rho}{\rho_0} & = v_{\rm{m}}\left|R_{\rm{m}}\right|\, g(x,y) \exp\left( -\frac{1}{2}\left(\frac{z-z_{\rm{m}}}{\sigma_z}\right)^2 \right) \notag\\
&\quad \times \exp\left( \frac{z}{2H} + k_{zi} z \right) \sin\left( \omega_{\rm{m}} t - k_{zr} \left(z-z_c\right) +\phi_{R_{\rm{m}}}\right), \label{eq:drho}	
\end{align}
where the subscript "m" refers to this monochromatic driver, and $\omega_{\rm{m}}$ is its angular frequency, $v_{\rm{m}}$ its velocity amplitude (see the 4th column of Table \ref{tab:simulation_3col}), $z_{\rm{m}}$ the central altitude of its pulsations with a vertical width determined by $\sigma_z$ (We follow \cite{Santamaria2015} to describe the pulsation shape of this monochromatic driver with a 2D Gaussian function, whose horizontal profile $g(x,y)$ is identical to that of the broadband driver and vertical profile is determined by parameters $z_{\rm{m}}=3$ Mm and $\sigma_z=0.25$ Mm). $P_{\rm{m}}$, $R_{\rm{m}}$, $\phi_{P_{\rm{m}}}$ and $\phi_{R_{\rm{m}}}$ are the amplitudes of pressure and density perturbations, as well as their corresponding relative phase shifts, which can be calculated via Equations (\ref{eq:Pn})-(\ref{eq:phiRn}) by a simple substitution of the angular frequency $\omega_n$ in these equations with $\omega_{\rm{m}}$.

This monochromatic driver is deployed between 2.25 Mm and 3.75 Mm (orange plane in Figure \ref{fig:1+}a) within the transition region above the broadband driver. It injects perturbations into grid cells spanning this height range to modulate passing waves without obstructing them, so its injection scheme is specially designed. At each application, the instantaneous perturbation value is added to existing fluid variables in these cells as an increment. Since the region satisfies $\beta<1$, the acoustic wave is the slowest mode here, and its cell traversal time is far longer than the simulation time step set by the CFL condition and governed by the globally fastest magnetosonic wave. Over a single time step, the $p$-mode perturbation from this driver barely changes due to its slow propagation. For example, the cell at $z = 3$ Mm has an acoustic traversal time of $\sim0.81$ s as determined by the local temperature, much longer than the typical $\sim0.02$ s time step. Continuous addition of perturbations at $\sim0.02$ s intervals would cause them to pile up inside cells due to slow propagation, effectively superposing roughly 40 injections at $z = 3$ Mm into a spuriously amplified pulse. To avoid such spurious amplification, all cells across the driver region inject a pulse at a uniform $0.81$ s interval, with amplitude computed from Equations (\ref{eq:dVz})-(\ref{eq:drho}). Since 3 Mm is in practice also the center of the vertical Gaussian profile of the 4 mHz pulse corresponding to $z_{\rm{m}}$ appearing in Equations (\ref{eq:dVz}), (\ref{eq:dp}), and (\ref{eq:drho}), the choice of the 0.81 s interval primarily protects the effective implementation of the main body of this pulse. As temperature in our model follows a fixed profile with only small accompanying perturbations, this injection interval can be kept time-independent in our simulations. This driver lies in the transition region where temperature varies rapidly, so 0.81 s is still slightly too fast for cooler cells. Some residual spurious amplification remains, but it affects cells with the lowest temperatures at the edge of the Gaussian profile only weakly, and no clearly destructive effect is observed in our computations. The 4 mHz perturbation has a period of 250 s, far longer than 0.81 s, so its waveform is injected into the simulated fluid with high resolution.

\section{Numerical results}\label{sec_results}
With the background atmosphere and drivers established, MHD wave propagation simulations are performed using MANCHA3D. In our simulations, the perturbations to the MHD equations (Equations (\ref{eqn_mhd_1})-(\ref{eqn_mhd_3})) are set to sufficiently small amplitudes, so that the propagation of the waves remains in the linear regime. This treatment is widely adopted in previous studies \citep[e.g., ][]{Santamaria2015,Miriyala2025}. The numerical results obtained from these simulations are presented and analyzed in this section.

\subsection{Simulation setup}\label{sec:Numerical results_Simulation Setup}
We present six distinct simulations in this paper, all performed with the same background atmosphere but different driver configurations (see Table \ref{tab:simulation_3col}). Simulation S1 employs only a broadband driver beneath the photosphere, with a perturbation amplitude of $v_0=2\times10^{-4}\ \rm{m\cdot s^{-1}}$. This amplitude matches the value used by  \cite{Miriyala2025}. In contrast, Simulations S2 and S3 both incorporate the broadband driver along with an additional 4 mHz monochromatic driver. While the amplitude of the broadband driver is maintained identical to that in S1, the amplitude of the monochromatic driver is set to match that of the broadband driver (S2) and be $10^4$ times larger than it (S3), respectively. In these three simulations, the vertical plane of wave propagation is parallel to the vertical plane containing the magnetic field lines, corresponding to $\phi=0^{\circ}$ (see Equation (\ref{eq:gxy}) for the definition of $\phi$, and see Figure \ref{fig:1+}b for the 3D spatial relationship between the driver pulse and the magnetic field). This is unfavorable for the double mode conversion. We therefore performed three additional complementary simulations (denoted S4, S5, and S6), in which $\phi$ is set to $70^{\circ}$ (Figure \ref{fig:1+}c). This value represents the midpoint of the optimal $60^{\circ}-80^{\circ}$ range for efficient double mode conversion suggested by \cite{Cally2008}, allowing us to systematically investigate the influence of this angle on the simulation results.

\begin{table}[htbp]
    \centering
    \caption{Simulations with different drivers}
    \label{tab:simulation_3col}
    \resizebox{\textwidth/2}{!}{%
    \begin{tabular}{c l c c c}
        \toprule
        Simulation ID & Driver & $v_0$ ($\mathrm{m} \cdot \mathrm{s}^{-1}$) & $v_{\rm{m}}$ ($\mathrm{m} \cdot \mathrm{s}^{-1}$) & $\phi$\\
        \midrule
        S1 & Broadband only &  $2 \times 10^{-4}$ & - & $0^{\circ}$\\
        S2 & Broadband + $4\,\mathrm{mHz}$ & $2 \times 10^{-4}$ & $2 \times 10^{-4}$ & $0^{\circ}$\\
        S3 & Broadband + $4\,\mathrm{mHz}$ & $2 \times 10^{-4}$ & $2$ & $0^{\circ}$\\
        S4 & Broadband only &  $2 \times 10^{-4}$ & - & $70^{\circ}$\\
        S5 & Broadband + $4\,\mathrm{mHz}$ & $2 \times 10^{-4}$ & $2 \times 10^{-4}$ & $70^{\circ}$\\
        S6 & Broadband + $4\,\mathrm{mHz}$ & $2 \times 10^{-4}$ & $2$ & $70^{\circ}$\\  
        \bottomrule
    \end{tabular}%
    }
\end{table}

\subsection{Characteristic projections for MHD mode separation}\label{sec:Numerical results_Characteristic}
To separate Alfv\'{e}n and magnetoacoustic modes in magnetically dominated plasmas ($\beta<1$), we perform a perturbation decomposition into the longitudinal, perpendicular, and transverse components, using a defined triad of unit vectors,

\begin{align}
\hat{e}_{\rm long} &= \left[\sin\theta\cos\phi,\;\sin\theta\sin\phi,\;\cos\theta\right], \label{eq:e_long}\\
\hat{e}_{\rm perp} &= \left[-\sin\phi\cos\phi\sin^2\theta,\;1-\sin^2\theta\sin^2\phi,\right. \notag \\
                   &\quad \left.-\cos\theta\sin\theta\sin\phi\right], \label{eq:e_perp}\\
\hat{e}_{\rm trans} &= \left[-\cos\theta,\;0,\;\cos\phi\sin\theta\right],\label{eq:e_trans}
\end{align}
where $\theta$ is the vertical inclination and $\phi$ is the same angle defined in Equation (\ref{eq:gxy}). The unit vector $\hat{e}_{\rm long}$ is oriented along the magnetic field direction, corresponding to the projection of slow waves. $\hat{e}_{\rm perp}$ is aligned with the asymptotic polarization direction perpendicular to the magnetic field, representing the projection of Alfv\'{e}n waves \citep{Cally2008,Miriyala2025}. $\hat{e}_{\rm trans}$ is defined as the cross product of $\hat{e}_{\rm long}$ and $\hat{e}_{\rm perp}$, which corresponds to the projection of fast waves. These three projections have been demonstrated to be highly effective in isolating the perturbations associated with the three distinct MHD wave modes \citep{Felipe2010,Khomenko2012}. It should be noted that the isotropic propagation of the fast wave below the equipartition layer ($\beta>1$) results in a mixture of fast and slow perturbations in both longitudinal and transverse components.

\subsection{Acoustic cutoff}
\begin{figure}[htbp]
	\centering
	\includegraphics[width=0.5\textwidth]{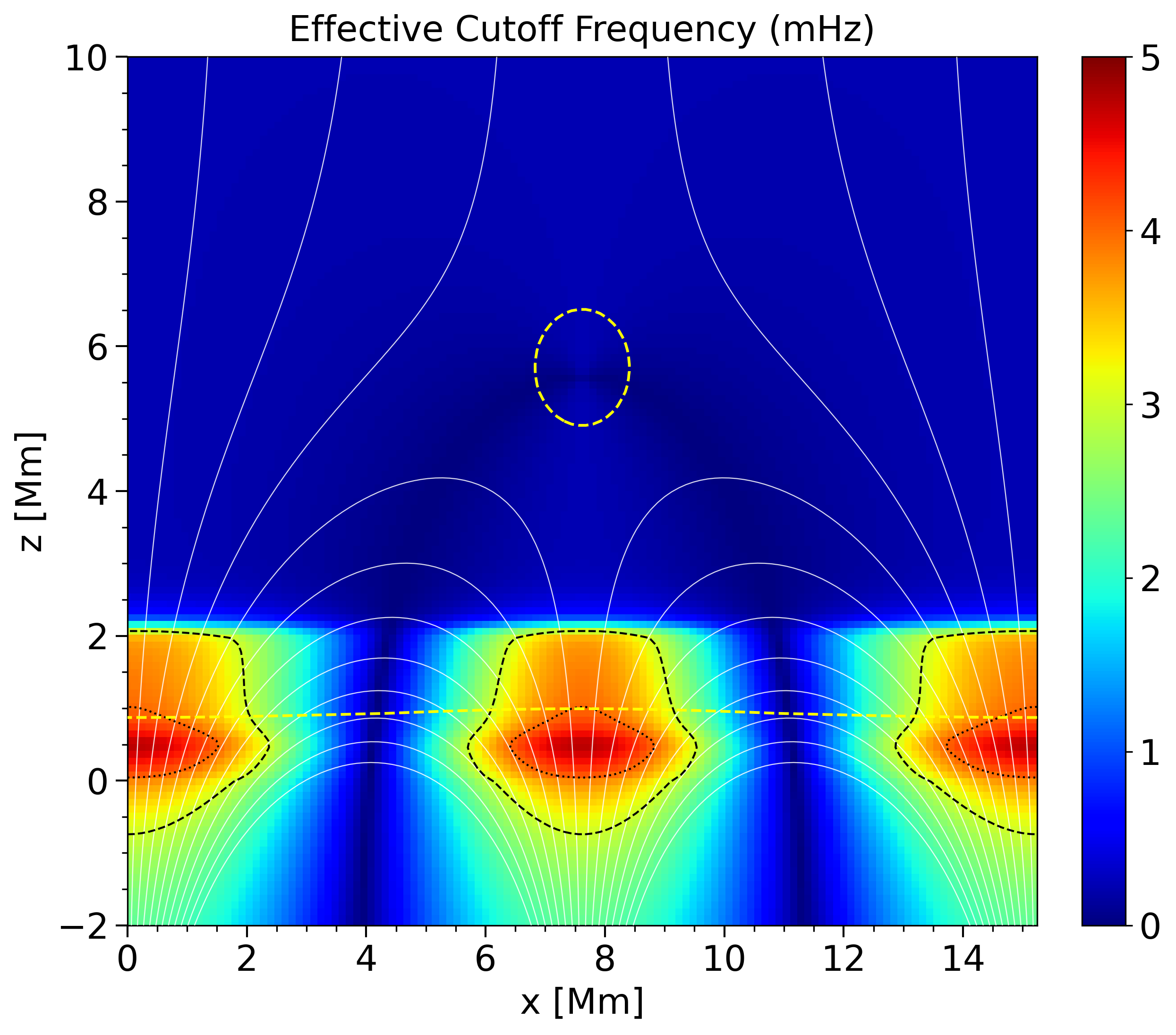}
	\caption{Effective acoustic cutoff frequency under background atmosphere (slice at $y=7.5$ Mm). White solid lines represent magnetic field lines. Black dashed lines and black dotted lines correspond to the cutoff frequency contours for $3\,\mathrm{mHz}$ and $4\,\mathrm{mHz}$, respectively. Yellow dashed circle and horizontal line both represent the contour of $\beta=1$.}
	\label{fig:effective_cutoff_frequency}
\end{figure}

The simulation study of \cite{Miriyala2025} reveals how the effect of acoustic cutoff filters the power spectrum of upward-propagating $p$-mode and ultimately generates power enhancement of coronal Alfv\'{e}n waves (with peak frequency of $\sim 4.5$ mHz) through mode conversion. This acoustic cutoff arises from gravitational stratification but is also modulated by magnetic field orientation. The corresponding effective cutoff frequency is \citep{Landgraf1997,Jimenez2011,Khomenko2012}
\begin{gather}\label{eq_cutoff_freq}
	\nu_{\mathrm{ac,eff}} = \frac{\gamma g}{4\pi c_\mathrm{s}} \cos\theta,
\end{gather}
where $\theta$ is the vertical inclination of the magnetic field, $c_\mathrm{s}$ is the isothermal sound speed. Figure \ref{fig:effective_cutoff_frequency} shows an $x$-$z$ slice of the effective acoustic cutoff frequency (calculated from Equation (\ref{eq_cutoff_freq})) in our model. The cutoff frequency contours at $3$ mHz (black dashed lines) and $4$ mHz (black dotted lines) are discontinuous, splitting into three distinct high-frequency islands. This morphology is primarily governed by the variation of $\theta$ (see Equation (\ref{eq_cutoff_freq})). This fragmented geometry of the acoustic cutoff layer fundamentally arises from the arched magnetic field topology incorporated in our model. At the apex of arch, $\cos\theta$ drops to zero, resulting in the effective acoustic cutoff frequency vanishing there and forming a actual leakage channel for acoustic modes. In contrast, such a feature is absent in the sunspot-like magnetic field adopted in \cite{Miriyala2025}, which explains the continuity observed in their acoustic cutoff layer (see their Figure 7).

\subsection{Propagation of waves}
\begin{figure*}[htbp]
    \centering
    \includegraphics[width=\textwidth]{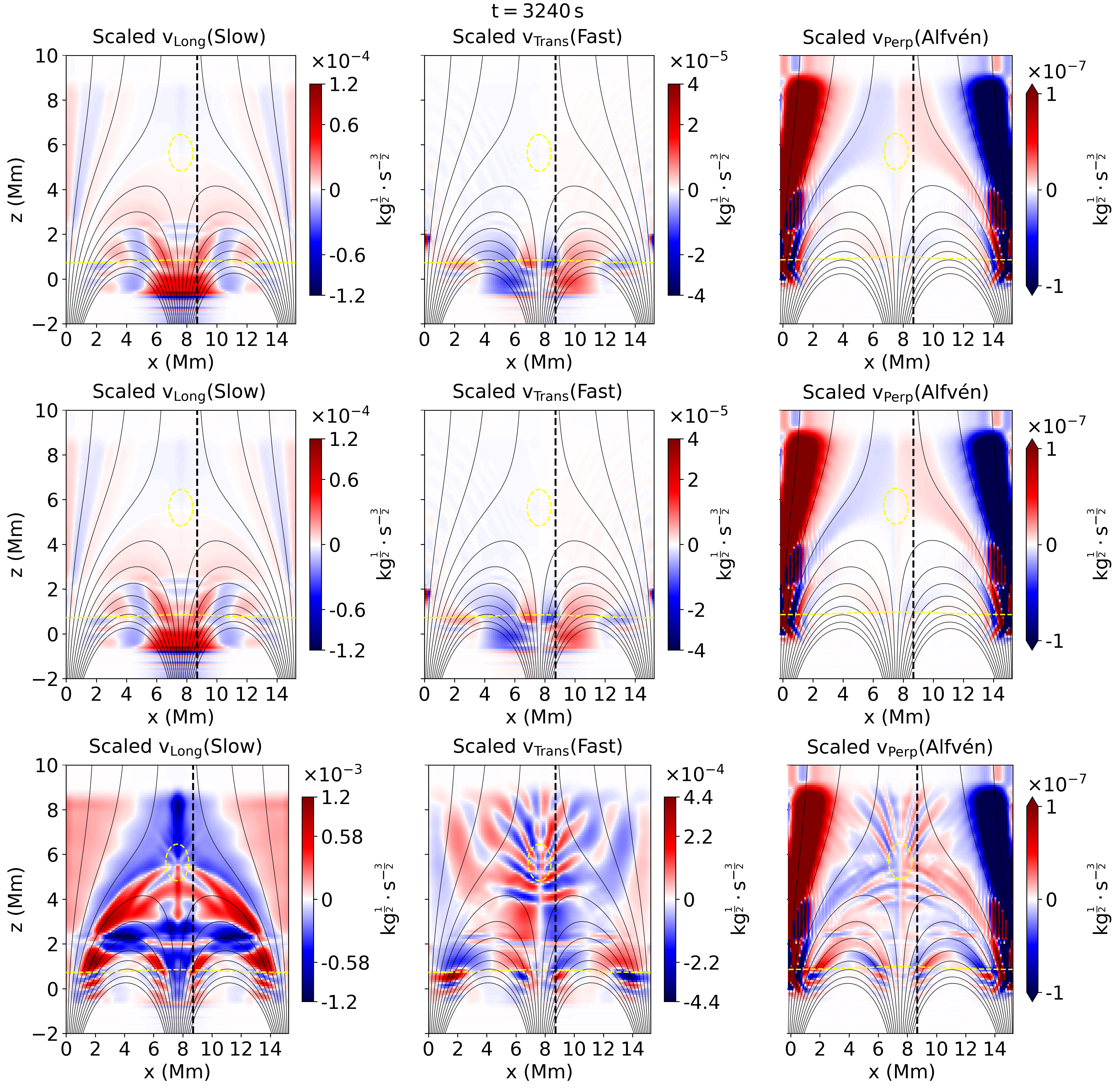}
    \caption{The projections of slow, fast and Alfv\'{e}n velocities at 3240 s are presented. The black solid lines represent magnetic field lines, and the yellow dashed circle and horizontal line both denote the contour of $\beta=1$. The vertical black dashed line at $x=8.76$ Mm marks the slicing position for Figure \ref{fig:time_height}. The panels in the top, middle and bottom rows correspond to Simulations S1, S2, and S3, respectively.}
    \label{fig:velocity_projection}
\end{figure*}

\begin{figure*}[htbp]
    \centering
    \includegraphics[width=\textwidth]{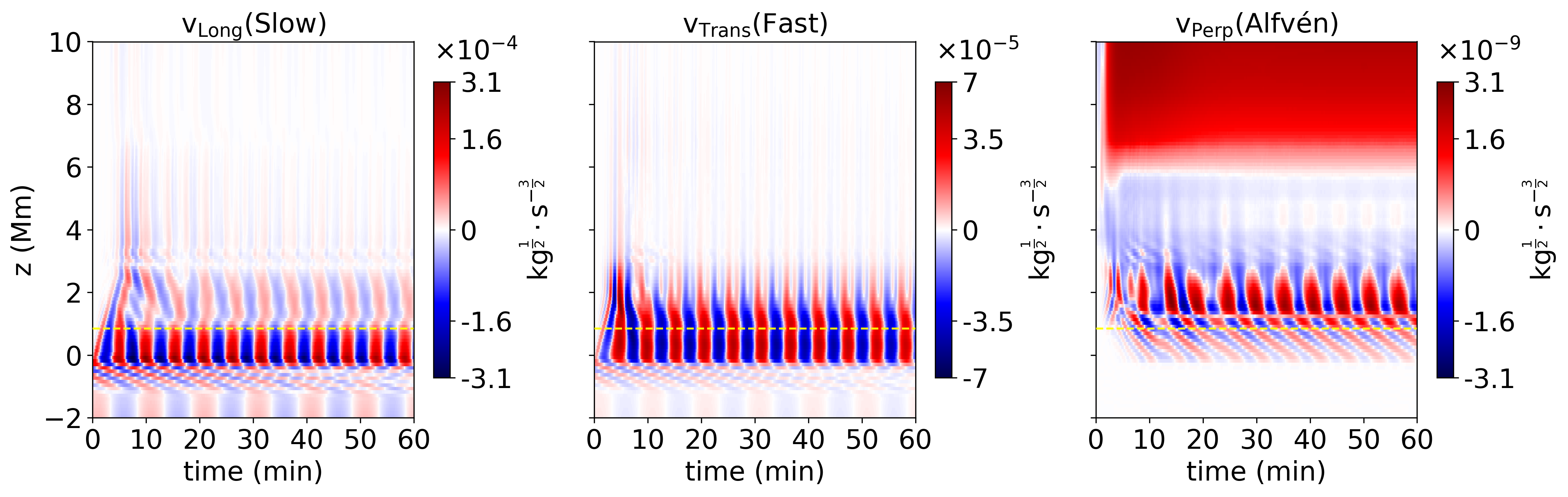}
    \includegraphics[width=\textwidth]{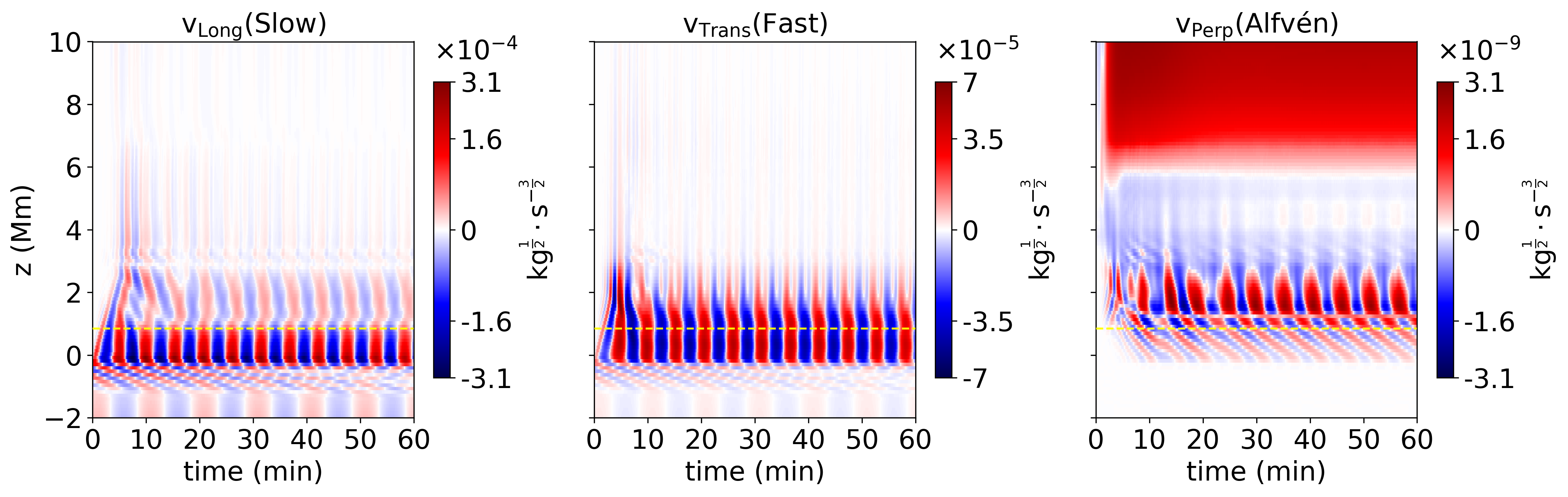}
    \includegraphics[width=\textwidth]{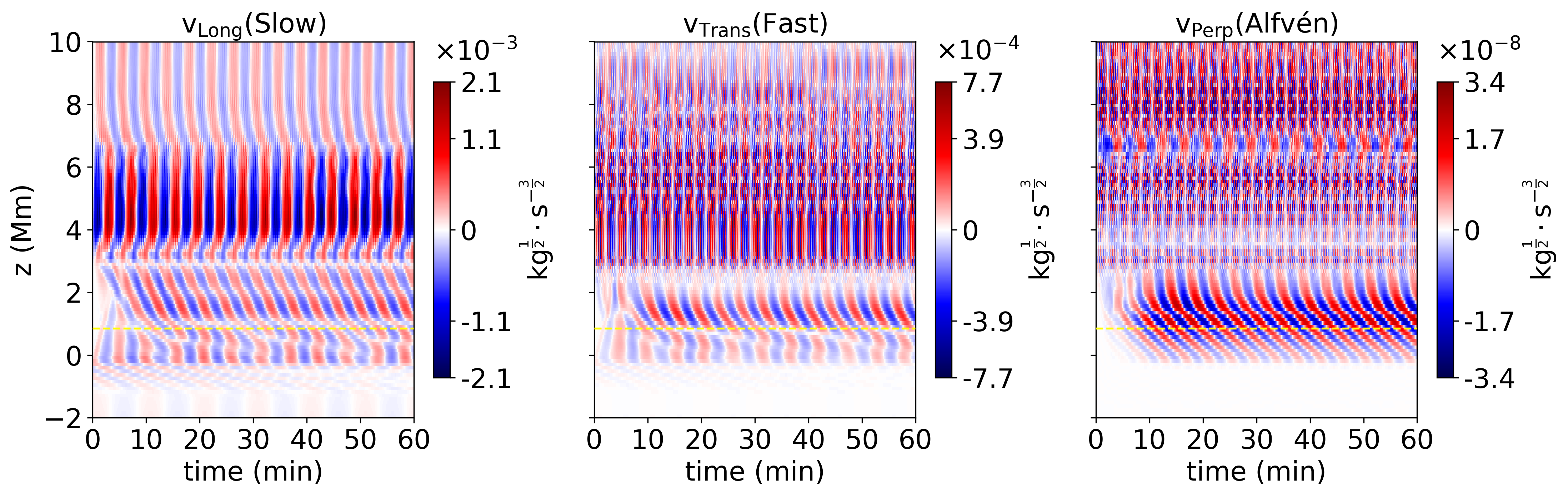}
    \caption{Time evolution plots of the projections of slow, fast, and Alfv\'{e}n velocities, corresponding to the slice located by vertical black dashed lines in Figure \ref{fig:velocity_projection}. The yellow dashed line denotes the height of $\beta=1$. The panels in the top, middle and bottom rows correspond to Simulations S1, S2, and S3, respectively.}
    \label{fig:time_height}
\end{figure*}

To investigate the propagation characteristics of waves in the quiet-Sun magnetic environment, we select S1, S2, and S3 as typical cases for detailed discussion. The wave propagation properties in the other three simulations (S4, S5, and S6) are analogous to those of the selected cases, so they are not presented separately. Figure \ref{fig:velocity_projection} shows the longitudinal (slow), transverse (fast) and perpendicular (Alfv\'{e}n) velocity projections along the defined unit vectors (equations (\ref{eq:e_long}), (\ref{eq:e_perp}) and (\ref{eq:e_trans})) with data recorded at $t=3240$ s, and the corresponding time evolution of these projections for the slice at $x=8.76$ Mm, which is close to the center of the driver's perturbations and does not pass through the magnetic null point (marked by vertical dashed lines in Figure \ref{fig:velocity_projection}), is shown in Figure \ref{fig:time_height}. For visualization, the longitudinal projection is scaled by $\sqrt{\rho_0 c_s}$ and the transverse and perpendicular projections are scaled by $\sqrt{\rho_0 v_{\rm{A}}}$. The magnitudes of the quantities in these two figures are the square root of the kinetic energy flux. All these setup details for Figure \ref{fig:velocity_projection} and Figure \ref{fig:time_height} are identical to those adopted in \cite{Miriyala2025}. The resulting wave propagation exhibits both similarities and comparable differences relative to the corresponding results reported in \cite{Miriyala2025} and \cite{Santamaria2015}. Instead of elaborating on those well-documented properties, we focus on the features directly relevant to the core objective of this work, which investigates the origin of 4 mHz power enhancement of coronal Alfv\'{e}n waves.

No direct visual distinction can be drawn between the corresponding panels in the top row (S1) and the middle row (S2) of both Figure \ref{fig:velocity_projection} and Figure \ref{fig:time_height}, even though S2 incorporates an extra 4 mHz monochromatic driver that is absent in S1. This demonstrates that all mode perturbations introduced by the 4 mHz driver in S2 are completely submerged in the disturbances generated by the subphotospheric broadband driver, despite the 4 mHz driver sharing the exact same perturbation amplitude as the broadband driver adopted in S1.

By sharp contrast, in simulation S3, the perturbation amplitude of this 4 mHz driver is increased by a factor of $10^4$. As a result, the entire computational domain is pervaded by prominent wave signals (see the bottom row in Figure \ref{fig:time_height}), and the propagation characteristics of all three waves show clear deviations from their counterparts in S1 and S2 (see the bottom row in Figure \ref{fig:velocity_projection}). In stark comparison, the three waves in S1 and S2 decay rapidly immediately after leaving the photosphere. This behavior is visualized as the gradual fading and whitening of the color in regions above $\sim3$ Mm in the top and middle row panels of Figure \ref{fig:velocity_projection} and Figure \ref{fig:time_height}. The broad red patch in the region above $\sim6$ Mm in the Alfv\'{e}n panel of Figure \ref{fig:time_height} is a spurious velocity projection caused by the hybrid diffusive-absorbing boundary condition (see Section \ref{sec:Numerical_Boundary} for details). Its time-invariant feature confirms that virtually no real Alfvén wave propagation exists in this region. 

The reflection of slow waves below the acoustic cutoff layer plays a critical role in the filtering effect of \cite{Miriyala2025}, which appears as horizontal stripes in the longitudinal velocity projection map. This feature is also identifiable in our S1 and S2 simulations (see the region at $x = 7.5$ Mm and $z \lesssim 2$ Mm in the top-left and middle-left panels of Figure \ref{fig:velocity_projection}). However, the acoustic cutoff layer in our model is not continuous, so slow waves can directly leak into the overlying higher atmosphere, transmitting the perturbation signatures from the subphotosphere upward into the corona (see Figures \ref{fig:spe} and \ref{fig:spe2}, where the $3.125$ mHz photospheric perturbation peak is preserved in the coronal power spectrum of slow waves)‌. 

Alfv\'{e}n waves are the key interest of our study. The three rightmost panels of Figure \ref{fig:velocity_projection} show that large values of Alfv\'{e}n wave projections in S1, S2, S3 are strongly concentrated in the left and right magnetic flux tubes (vertical red/blue stripes), exceeding those in the middle region by 2 - 3 orders of magnitude. We restrict the color range to reveal the faint middle signals, leading to heavy saturation in the two flux tube zones. More wave properties in these flux tubes and the middle domain will be addressed in the following Section \ref{sec:Numerical results_Coronal Power Spectrum}.

\subsection{Coronal power spectrum}\label{sec:Numerical results_Coronal Power Spectrum}
\begin{figure*}[htbp]
	\centering
	\includegraphics[width=\textwidth]{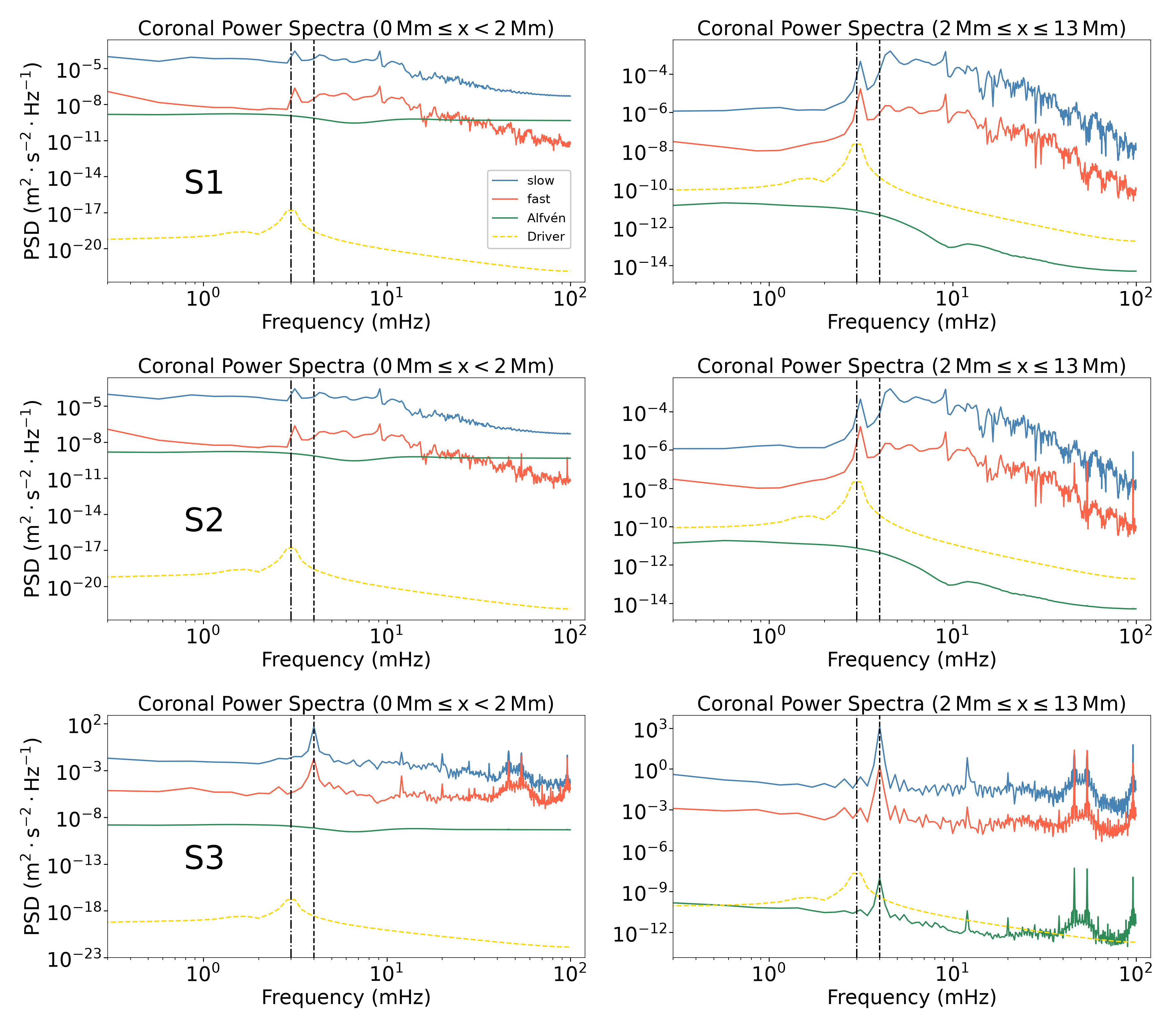}
	\caption{Coronal MHD wave power spectra obtained at the height $z=4.52$ Mm, computed for two distinct horizontal intervals. The blue, red, and green curves respectively represent the averaged velocity power of slow, fast, and Alfv\'{e}n waves. Panels on the left side cover the horizontal range 0 Mm $\leq x <$ 2 Mm, corresponding to the region with the left flux tube. Panels on the right side cover the horizontal range 2 Mm $\leq x \leq$ 13 Mm, which refers to the extended middle domain. The vertical black dash-dotted and dashed lines in all panels mark the characteristic frequencies 3 mHz and 4 mHz respecively. The top, middle, and bottom rows of the figure correspond to the results from Simulations S1, S2, and S3 in sequence.}
	\label{fig:spe}
\end{figure*}

As mentioned in Section \ref{sec:intro}, to elucidate the possible physical mechanism that leads to the ubiquitous 4 mHz Alfv\'{e}n wave power enhancement across solar cycles \citep{Morton2019}, we specifically examine in Simulation S1 whether the filtering mechanism demonstrated by \cite{Miriyala2025} remains effective under the quiet-Sun magnetic environment. The top row of Figure \ref{fig:spe} shows the PSDs of the various wave modes in S1, where the blue, red, and green lines correspond to the slow, fast, and Alfv\'{e}n waves, respectively, all taken at $z=4.52$ Mm, just below the magnetic null point and well away from the hybrid diffusive-absorbing boundary condition imposed above 6 Mm. To study how the wave properties vary across the domain, we artificially divide it into two contiguous horizontal intervals and measure the PSDs separately. These intervals are the left magnetic flux tube (0 Mm $\leq x <$ 2 Mm) and the middle region (2 Mm $\leq x \leq$ 13 Mm) that holds the bulk of the driver's perturbations. The right-side flux tube is omitted because the symmetric configuration of our model yields almost the same PSD as that of the left one. For ease of comparison, the PSD of the subphotospheric perturbation (yellow dashed line, measured at $-0.86$ Mm) is also shown, along with vertical reference lines marking the 3 mHz and 4 mHz frequencies (vertical dash-dotted and dashed lines, respectively). As is clearly evident from these two panels, the PSDs of the fast and slow modes exhibit similar shapes, whereas the corresponding Alfv\'{e}n wave PSD is remarkably smooth and bears little resemblance to those of the magnetoacoustic modes. In particular, both the fast and slow mode PSDs show a distinct power enhancement at $\sim3$ mHz, which is directly boosted by the perturbations from the subphotospheric broadband  driver (see the yellow dashed line). In sharp contrast, this $\sim3$ mHz enhancement is completely absent in the Alfv\'{e}n wave PSD, and even the anticipated $\sim4$ mHz enhancement is not detected at all. These indicate that the efficiency of double mode conversion in S1 is very low, with $p$-mode perturbation of the broadband driver failing to be effectively modulated into the Alfv\'{e}n waves. However, as a result of the filtering effect of the complex magnetic environment, it is evident that high-frequency signals above $\sim3$ mHz in the PSDs of both the fast and slow modes are significantly enhanced, a feature that can be clearly discerned from the comparison between the PSDs of magnetoacoustic modes and the subphotospheric perturbation (the latter of which shows a rapid power drop-off above $\sim 3$ mHz that the former does not). In particular, a pronounced enhancement is observed at $4.75$ mHz (albeit not the strongest), which is reminiscent of the $4.5$ mHz enhancement reported by \cite{Miriyala2025} in their simulations. This suggests that the high-frequency enhancement effect associated with the magnetic environment reported by \cite{Miriyala2025} is also present in our model though this enhancement fails to be effectively modulated into the Alfv\'{e}n waves.

To conduct a comparative analysis against S1, an additional 4 mHz monochromatic driver located in the coronal region at $\sim3$ Mm altitude (as set according to the results of our Model-2025) is introduced in S2 and S3. The perturbation amplitude of this monochromatic driver adopted in S2 is completely consistent with that in S1, while the one in S3 is increased by 4 orders of magnitude (see Table \ref{tab:simulation_3col} for the configuration of drivers). The results clearly show that in the magnetoacoustic modes of S2, the 4 mHz monochromatic characteristic signal is fully covered by the broadband perturbation signal from the subphotosphere, which eventually makes the distribution features of PSD of all wave modes in S2 highly consistent with those in S1 (see the middle row panels in Figure \ref{fig:spe}). In S3, by contrast, the 4 mHz magnetoacoustic signal with amplified amplitude completely suppresses the broadband perturbation background from the subphotosphere, forming a highly distinguishable 4 mHz enhancement (see the bottom row panels in Figure \ref{fig:spe}). Most critically, S3 exhibits the expected, clearly identifiable 4 mHz enhancement in its Alfv\'{e}n wave PSD, but this enhancement is confined to the middle region of the computational domain (see the right panel, bottom row, Figure \ref{fig:spe}) and is absent from the flux tube region (see the left panel, bottom row, Figure \ref{fig:spe}). This result indicates that the 4 mHz driver with its amplitude increased by $10^4$ times (an amplification just sufficient to produce the 4 mHz enhancement in the Alfv\'{e}n wave PSD) can effectively couple and modulate the characteristic signal at this frequency into coronal Alfv\'{e}n waves under the magnetic environment of the quiet-Sun considered here. It therefore supports the feasibility of the scenario we proposed in \cite{Xue2025}, although the amplitude ratio between the two drivers is a free parameter of the model rather than a quantity constrained by observations. In addition, since this driving mechanism is not blocked by the chromosphere during propagation, it can offer a plausible explanation for the observed ubiquity of the 4 mHz coronal signal across the solar cycle \citep{Morton2019}, provided that the relative perturbation amplitude is sufficiently large.

Looking at S2 and S3, they both exhibit the same ineffective double mode conversion characteristics as S1 (the PSDs of the fast and slow modes are similar, while that of the Alfv\'{e}n mode is distinctly different, with its power being the lowest among all three modes). This feature is in stark contrast to the efficient double mode conversion characteristics demonstrated in \cite{Miriyala2025}, where the PSDs of the fast, slow and Alfv\'{e}n modes are similar, and the Alfv\'{e}n mode is not the lowest power but significantly larger than the slow mode. This substantial difference arises because the relative orientation between the perturbation and the magnetic field determines the efficiency of double mode conversion. Our S1, S2 and S3 all adopt a configuration where the wave propagation plane is parallel to the plane containing the magnetic field lines, corresponding to $\phi=0^{\circ}$. This represents an extremely inefficient case that lies far outside the efficient range of $\phi=60^{\circ}-80^{\circ}$ for double mode conversion proposed by \cite{Cally2008}. In contrast, the results presented in \cite{Miriyala2025} correspond to the scenario with optimal efficiency. To make our study more comprehensive, we performed three additional simulations S4, S5 and S6 (corresponding to S1, S2 and S3 respectively), all configured with $\phi=70^{\circ}$, which is exactly the median value of the efficient interval recommended by \cite{Cally2008} \footnote{Notably, ideal MHD fully suppresses fast-Alfv\'{e}n mode conversion at $\phi=0^{\circ}$ \citep{Cally2011}. Activating MANCHA3D’s non-ideal MHD modules introduces an equivalent Hall effect that rotates magnetic perturbation polarization, enabling this mode conversion \citep{Cally2015,Gonzalez-Morales2019}. The weak Alfv\'{e}n mode conversion observed in S1–S3 confirms non-ideal effects are suppressed to the pre-calibrated low level.}.

\begin{figure*}[htbp]
	\centering
	\includegraphics[width=\textwidth]{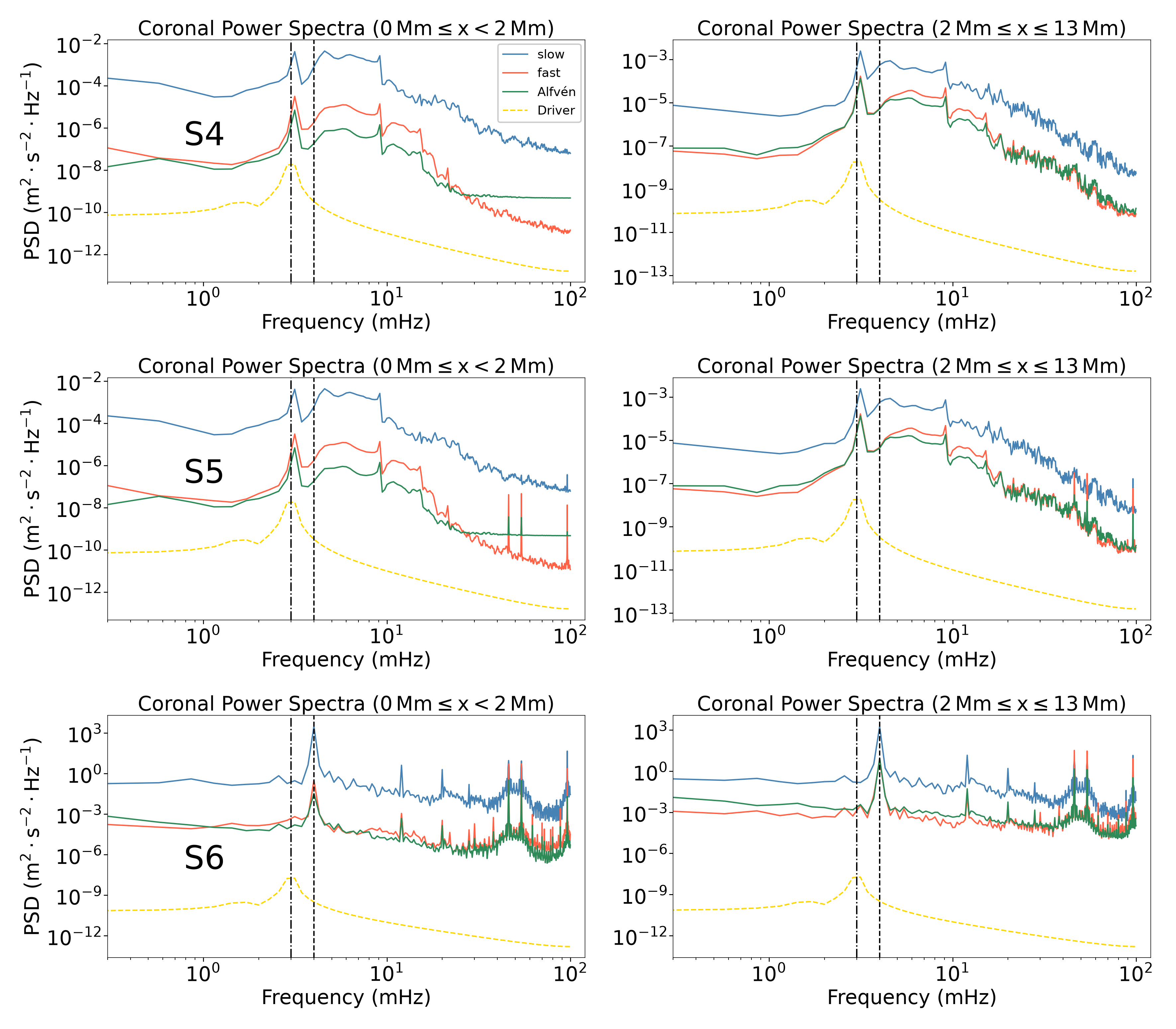}
	\caption{Coronal power spectra of MHD waves. All the settings in this figure are exactly identical to those in Figure \ref{fig:spe}.}
	\label{fig:spe2}
\end{figure*}

Figure \ref{fig:spe2} displays the PSDs obtained from S4, S5 and S6. The most striking difference compared with Figure \ref{fig:spe} is that the PSD profiles of all Alfv\'{e}n modes, in both the magnetic flux tube and the middle region, become highly similar to those of the magnetoacoustic modes, and their power amplitudes are generally comparable to those of the fast mode. These features clearly demonstrate the effectiveness of exciting coronal Alfv\'{e}n waves via the double mode conversion in these three simulations, as anticipated for $\phi = 70^{\circ}$. Furthermore, analogous to the behavior of S1 and S2, the PSDs of S4 and S5 are largely consistent, except for three additional spurious high-frequency enhancements that appear in the PSDs of the fast and Alfv\'{e}n modes in S5 at frequencies above 40 mHz. These spurious enhancements are artificial signatures introduced by the 4 mHz monochromatic driver, because the same phenomenon also exists in S6, which incorporates the 4 mHz driver, while it is completely absent in S4 that does not include the 4 mHz driver. Looking back at S3, these three peaks can also be identified at exactly the same high-frequency positions, whereas they do not emerge in S2 due to the low efficiency of double mode conversion.

In addition, consistent with the results observed in S1 and S2, the dominant enhancement peak for all modes in S4 and S5 appears at $3.125$ mHz, which matches the peak perturbation frequency of the subphotospheric broadband driver, while the expected enhancement at 4 mHz still does not appear. This anticipated 4 mHz enhancement, just as in the case of S3, only emerges in S6, where the perturbation amplitude of the 4 mHz driver is increased. This indicates that even with significantly improved double mode conversion efficiency, 4 mHz power enhancement of coronal Alfv\'{e}n waves is unlikely to be generated by perturbations from the subphotosphere in the quiet-Sun magnetic environment considered here, which suggests that our proposed scenario of a monochromatic source located above the chromosphere is a plausible alternative \citep{Xue2025}.

\section{Discussion and conclusion}\label{sec_conclusion}
Six simulations of MHD wave propagation with distinct configurations have been performed in this work (see Table \ref{tab:simulation_3col} for the details). All runs are embedded in a quiet-Sun magnetic configuration adopted from \cite{Santamaria2015}, which is fundamentally different from the sunspot-type magnetic field used in \cite{Miriyala2025}. These simulations are intended as a controlled numerical experiment. They are designed to test whether a given set of wave driving and mode conversion processes can, in principle, produce the observed 4 mHz signature, rather than to reproduce the real quiet Sun quantitatively.

Simulations S1 and S4 only adopt a broadband driver from \cite{Miriyala2025}. The results of these two runs reveal that neither low nor high mode conversion efficiency can yield the expected $\sim4$ mHz power enhancement, instead, a prominent peak at $\sim3$ mHz, which unambiguously originates from the direct forcing by subphotospheric motions of the broadband driver. When combined with the results of \cite{Miriyala2025}, where their model successfully reproduced the $\sim4$ mHz power enhancement, this outcome suggests that the magnetic configuration plays an important role in shaping the coronal Alfv\'{e}n wave PSD generated via double mode conversion. However, since quiet-Sun regions occupy a far larger fraction of the solar surface than sunspots, and their local magnetic topologies are likely far more complex than the simplified configuration adopted in this work, our results indicate that photospheric perturbation filtering alone is unlikely to be sufficient to fully account for the observational 4 mHz enhancement reported in \cite{Morton2019}, although a definitive assessment must await simulations that adopt more realistic magnetic topologies.

Simulations S2 and S5 are constructed by adding an extra 4 mHz monochromatic driver to the baseline setups of S1 and S4, respectively. This additional driver is placed at $\sim3$ Mm, right at the coronal base immediately adjacent to the solar transition region. This configuration is motivated by our earlier results in \cite{Xue2025}, where we proposed that the 4 mHz enhancement of coronal Alfv\'{e}n waves arises from the excitation of $p$-mode oscillations in the vicinity of the transition region, and the subsequent MHD mode conversion. In both S2 and S5, the perturbation amplitude of the 4 mHz monochromatic driver is set to be identical to that of the coexisting broadband driver. This choice is made only for convenience of comparison, and it rests on no direct observational or theoretical constraint. The amplitudes of both drivers are prescribed rather than derived. The simulation results show that, for this adopted amplitude and regardless of the mode conversion efficiency, the signals from the 4 mHz driver are completely swamped by the perturbations launched by the subphotospheric broadband driver. Under the low-efficiency regime, no measurable 4 mHz excess can be identified in the Alfv\'{e}n wave PSD (S2), while under the high-efficiency regime, a dominant enhancement appears at $\sim3$ mHz instead (S5).

Simulations S3 and S6 are further modified from S2 and S5, by amplifying the perturbation amplitude of the 4 mHz monochromatic driver to be four orders of magnitude larger than that of the broadband driver. This factor of $10^4$ is deliberately chosen to represent an extreme, rather than a physically constrained, ratio, at which the Alfv\'{e}n wave PSD of S3 just barely exhibits a weak 4 mHz enhancement, while S6 inherits the same factor solely for convenience of comparison. The results show that a distinct $\sim4$ mHz power enhancement emerges in the coronal Alfv\'{e}n wave PSD even under the unfavorable low mode conversion efficiency condition, and this feature becomes far more pronounced when the conversion efficiency is elevated. It is also clearly evident that the perturbations originating from the 4 mHz monochromatic driver fully suppress the signals carried by the subphotospheric broadband driver, leaving a single dominant peak at 4 mHz in the power spectrum. Accordingly, these runs should be regarded as demonstrating that the mechanism considered here is capable of producing a 4 mHz enhancement when the driving amplitude is sufficiently large, rather than as evidence that this mechanism is the actual origin of the observed signal.

An additional idealization inherent to all six runs concerns the geometrical arrangement of the drivers. Both drivers are centered on the computational domain and share an identical horizontal Gaussian profile $g(x,y)$ that is symmetric with respect to the magnetic structure. Consequently, the two flux tubes are equivalent and only one of them needs to be analyzed (Section \ref{sec:Numerical results_Coronal Power Spectrum}). Such a symmetric configuration represents a very particular case. In the real quiet Sun, the wave source is unlikely to coincide with the center of the magnetic structure, and asymmetries in both the source position and the magnetic topology may redistribute the mode conversion efficiency and modify the resulting coronal wave spectrum. This asymmetric, and physically more realistic, situation lies beyond the scope of the present work, and we therefore do not claim that the symmetric results obtained here are representative of the general case.

Consistent with the conventions established in \cite{Miriyala2025} and \cite{Santamaria2015}, all driver perturbations in our simulations are kept sufficiently weak to ensure that no shocks develop during the wave propagation, even though the fully nonlinear MANCHA3D code is utilized for all computations. We note that the current simplified model does not incorporate several key physical processes, including the ionization degree variation of plasma, radiative cooling, and a comprehensive treatment of heating. These omissions also introduce uncertainties to the conclusions drawn from the present study, which calls for further validation using more sophisticated models that better approximate the realistic solar atmospheric conditions. Model-2025, by contrast, is a fully hydrodynamic framework that includes ionization variations, radiative cooling and prescribed artificial heating, and it only demonstrated the plausibility of generating a 4 mHz monochromatic p-mode source within the transition region. The present work, on the other hand, only validates the feasibility of exciting the 4 mHz enhancement in the Alfvén wave power spectrum via double mode conversion from such a localized perturbation source. Therefore, a fully MHD simulation that incorporates all the aforementioned atmospheric processes represents a necessary and logical next step to unravel the underlying physical origin of this well-observed phenomenon, which will be prioritized in our future work.

%%%%%%%%%%%%%%%%%%%%%%%%%%%%%%%%%%%%%%%%%%%%%%%%%%%%%%%%%%%%%%

\begin{acknowledgements}
	This work was supported by the National Key R\&D Program of China (Grant No. 2023YFA1607902), and the National Natural Science Foundation of China (Grant No. 12221003 and 12494572).
\end{acknowledgements}

%=== arXiv：内联参考文献（aa2arxiv.py 注入，内容即 .bbl 全文）===

%=== /arXiv ===

\end{document}